\documentclass[aps,rmp,twocolumn,showkeys,amsmath,amssymb,nofootinbib,superscriptaddress,floatfix,reprint,shortbibliography]{revtex4-2}
\usepackage{graphicx}
\usepackage{latexsym}
\usepackage{amsmath}
\usepackage{amsfonts}
\usepackage{amssymb}

\usepackage{bm}
\usepackage{color}
\usepackage{txfonts}
\usepackage{float}
\usepackage{url}
\usepackage[colorlinks=true, urlcolor=blue, linkcolor=blue, citecolor=blue, pdftex]{hyperref}
\usepackage{ulem}
\usepackage{graphicx}
\usepackage{extpfeil}
\usepackage{subfigure}
\usepackage{physics}
\usepackage{setspace}
\AtBeginDocument{\setcitestyle{numbers,square,comma}}
\DeclareUnicodeCharacter{2212}{-}

\begin{document}

\newcommand{\fig}[2]{\includegraphics[width=#1]{#2}}
\newcommand{\la}{{\langle}}
\newcommand{\ra}{{\rangle}}
\newcommand{\dg}{{\dagger}}
\newcommand{\upa}{{\uparrow}}
\newcommand{\dna}{{\downarrow}}
\newcommand{\ab}{{\alpha\beta}}
\newcommand{\ias}{{i\alpha\sigma}}
\newcommand{\ibs}{{i\beta\sigma}}
\newcommand{\hH}{\hat{H}}
\newcommand{\hn}{\hat{n}}
\newcommand{\hc}{{\hat{\chi}}}
\newcommand{\hU}{{\hat{U}}}
\newcommand{\hV}{{\hat{V}}}
\newcommand{\br}{{\bm r}}
\newcommand{\bk}{{{\bm k}}}
\newcommand{\bq}{{{\bm q}}}
\newcommand{\bp}{{{\bm p}}}
\def\gsim{~\rlap{$>$}{\lower 1.0ex\hbox{$\sim$}}}
\setlength{\unitlength}{1mm}
\newcommand{{\vhf}}{$\chi^\text{v}_f$}
\newcommand{{\vhd}}{$\chi^\text{v}_d$}
\newcommand{{\vpd}}{$\Delta^\text{v}_d$}
\newcommand{{\ved}}{$\epsilon^\text{v}_d$}
\newcommand{{\vved}}{$\varepsilon^\text{v}_d$}
\newcommand{\pprl}{Phys. Rev. Lett. \ }
\newcommand{\pprb}{Phys. Rev. {B}}

 \title{The Zhang--Rice Singlet in Cuprates}

\author{Fu-Chun Zhang}
%\email{fuchun@ucas.ac.cn}
\affiliation{Kavli Institute for Theoretical Sciences, University of Chinese Academy of Sciences,
	Beijing, 100190, China}
	
\affiliation{School of Physical Science and Technology, ShanghaiTech University, Shanghai 201210, China}

 \author{Kun Jiang}
 %\email{jiangkun@iphy.ac.cn}
 \affiliation{Beijing National Laboratory for Condensed Matter Physics and Institute of Physics, Chinese Academy of Sciences, Beijing 100190, China}

\date{\today}

\begin{abstract}
The Zhang--Rice singlet connects the copper--oxygen charge-transfer physics of cuprates to Anderson's doped-Mott-insulator picture. A doped oxygen ligand hole binds antiferromagnetically to a copper moment, forming a spin singlet that acts as a mobile vacancy in an effective one-band model. We review the physical origin of this composite state, its role in constructing low-energy Hamiltonians, and numerical supports. We also summarize complementary evidence from nuclear magnetic resonance (NMR), soft x-ray absorption (XAS), angle-resolved photoemission (ARPES) , and scanning tunnelling microscopy (STM). These results establish the Zhang--Rice singlet as a central organizing concept for hole-doped cuprates.
\end{abstract}

\maketitle

\section{Introduction}
\label{sec:introduction}

\begin{figure}[t]
	\centering
	\includegraphics[width=\columnwidth]{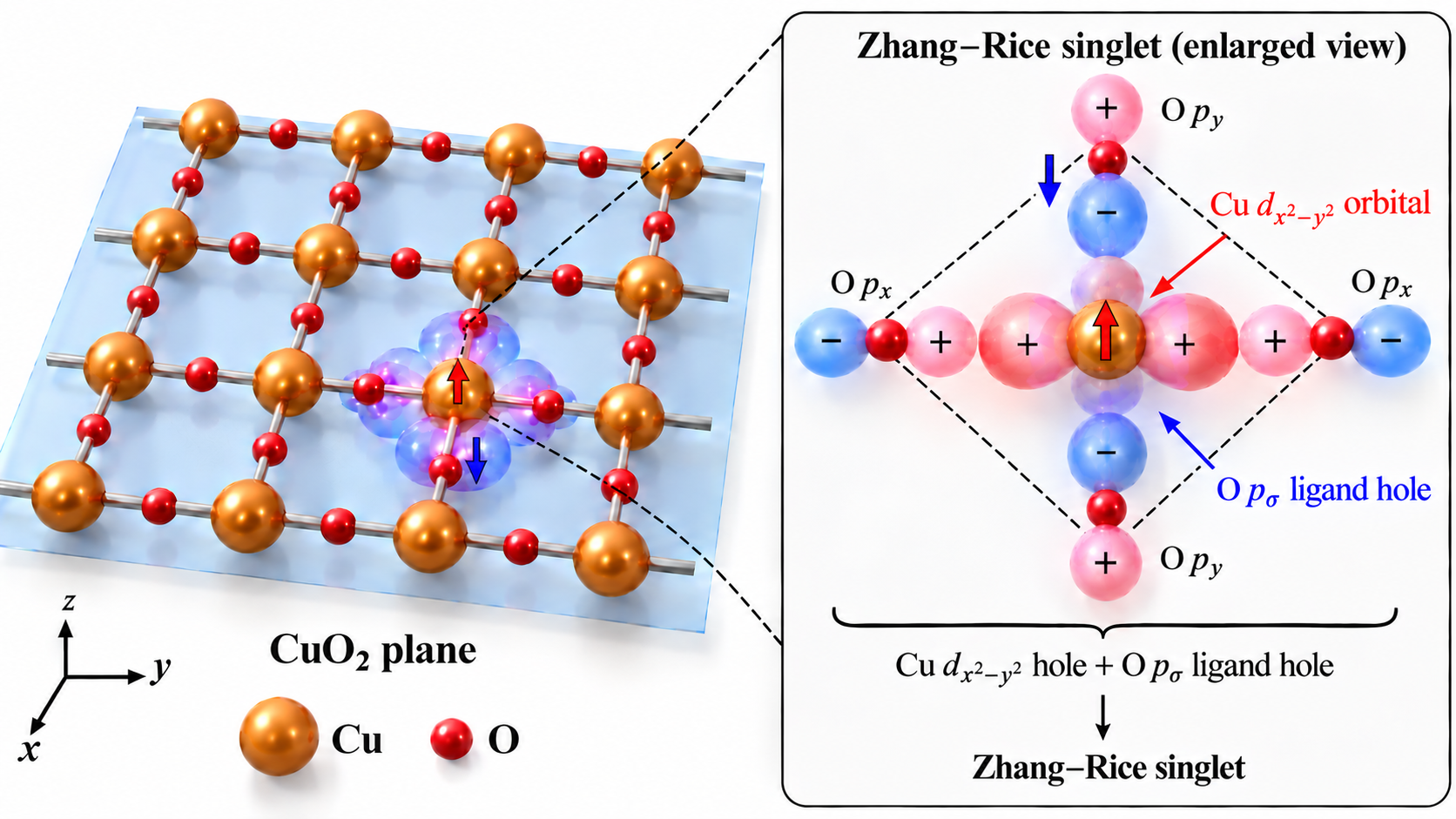}
	\caption{Schematic illustration of the CuO$_2$ plane and the Zhang--Rice singlet. The essential low-energy physics of cuprate superconductors resides in the CuO$_2$ planes. The formation of Zhang--Rice singlets provides the microscopic basis for an effective one-band description of the CuO$_2$ plane.}
	%Left: Cu sites (orange) form a square lattice with O sites (red)
	%between neighboring Cu ions; the highlighted region marks a Cu-centered
	%ligand-hole state. Right: enlarged view of a CuO$_4$ unit, showing the Cu
	%$d_{x^2-y^2}$ orbital and the surrounding bond-directed O $p_\sigma$
	%orbitals. A hole in the symmetry-adapted ligand combination couples to the
	%Cu moment to form a local spin singlet. The signs indicate schematic orbital
	%phases, and the opposed arrows illustrate the spin coupling; the singlet is
	%a quantum superposition of the two opposite-spin configurations. When
	%separated from competing local states, this composite provides the effective
	%vacancy of a projected one-band model.}
\label{fig:cuo2_zr}
\end{figure}

Forty years have passed since the discovery of high-temperature superconductivity in the cuprates \cite{Bednorz1986}. The cuprate superconductors opened an entirely new chapter in condensed-matter physics, establishing superconductivity at temperatures far beyond those accessible in conventional superconductors and stimulating an extraordinary expansion of both experimental and theoretical studies of correlated quantum matter \cite{LeeNagaosaWen2006,Keimer2015}. Over the past four decades, tremendous progress has been achieved. Cuprates continue to host the highest superconducting transition temperatures among established bulk superconductors at ambient pressure \cite{Schilling1993}; the predominantly \(d\)-wave symmetry of their superconducting state has been firmly established by phase-sensitive experiments \cite{Harlingen_PhysRevLett.71.2134,Tsuei_PhysRevLett.73.593,TsueiKirtley2000}; and their studies have promoted major advances in angle-resolved photoemission spectroscopy \cite{Damascelli2003} and scanning tunnelling microscopy and spectroscopy \cite{Fischer2007}. More broadly, cuprates have profoundly deepened our understanding of quantum many-body systems, while at the same time revealing new puzzles involving Mott physics, pseudogaps, strange metals, charge order, and unconventional superconductivity.

Despite these advances, the route toward a complete microscopic theory of the cuprates remains unsettled. One of the most influential ideas was proposed by P. W. Anderson shortly after the discovery of high-\(T_c\) superconductivity: the essential physics of the cuprates should be understood as that of a Mott insulator driven metallic and superconducting by carrier doping \cite{Anderson1987,Anderson2004}. This proposal was closely connected to Anderson's earlier resonating-valence-bond (RVB) concept, introduced in 1973 in the context of a frustrated triangular-lattice antiferromagnet \cite{Anderson1973}. In the RVB picture, quantum fluctuations allow spin singlets to resonate among different valence-bond configurations, providing an alternative to conventional magnetic order. Applied to the cuprates, this idea suggested that doping a quantum antiferromagnet could transform pre-existing singlet correlations into a superconducting state. This perspective naturally motivated effective descriptions based on the one-band Hubbard model and, in the strong-coupling limit, the \(t\)-\(J\) model.

A fundamental question, however, immediately arises. The CuO\(_2\) plane is microscopically not a one-band system. Its low-energy electronic structure involves strongly hybridized Cu \(3d_{x^2-y^2}\) and O \(2p_\sigma\) orbitals \cite{Emery_PhysRevLett.58.2794,Varma1987}, and the parent cuprates are more appropriately classified as charge-transfer insulators than as conventional single-band Mott insulators \cite{Zaanen1985}. In particular, a doped hole acquires substantial oxygen character rather than simply creating a Cu \(d^8\) configuration. Why, then, should a one-band Hubbard or \(t\)-\(J\) Hamiltonian provide an appropriate low-energy description of the doped CuO\(_2\) plane?

The Zhang–Rice singlet provides a microscopic answer to this question \cite{ZhangRice1988}. They showed that the symmetry-adapted oxygen ligand hole surrounding a Cu ion couples antiferromagnetically to the Cu ($S=\frac{1}{2}$) moment and form a local spin singlet. This composite Cu–O state can then be identified with a single doped hole in an effective one-band description, providing a microscopic bridge between the multiband charge-transfer physics of the CuO\(_2\) plane and the one-band models underlying much of the modern theory of cuprate superconductivity \cite{RiceMilaZhang1991,Hybertsen1990}. In this review, we revisit the microscopic origin of the Zhang–Rice singlet, its role in deriving effective low-energy Hamiltonians, the experimental evidence supporting the picture, its regime of validity and limitations, and its broader connection to ligand-hole physics in correlated transition-metal oxides.

%\section{cuprates}
\section{From $La_2CuO_4$ Chemistry to Anderson's One-Band Mott Picture}
\label{sec:mott_picture}
Let us begin with the reasoning that led Anderson to regard La$_2$CuO$_4$ as a Mott insulator.
A natural starting point is the elementary chemistry of the parent compound. This was also essentially the route taken by Anderson in his early thinking about high-temperature superconductivity \cite{Anderson1987,Anderson2011}. In La$_2$CuO$_4$, taking the chemically stable valences La$^{3+}$ and O$^{2-}$, the charge neutrality requires the nominal valence of copper is Cu$^{2+}$, which has a $3d^9$ electronic configuration, corresponding to a single hole in the Cu $3d$ shell \cite{Kastner1998}.

%This simple valence-counting argument already reveals an essential feature of the parent cuprates: the CuO$_2$ plane contains an open $d$ shell and therefore cannot be regarded as a conventional closed-shell band insulator. To determine which Cu orbital carries the unpaired spin, one must further consider the local crystal environment.

The five Cu $3d$ orbitals are degenerate for an isolated ion. In an octahedral ligand environment, this degeneracy is lifted into a lower-energy $t_{2g}$ manifold,\{d$_{xy}$,d$_{xz}$,d$_{yz}$\}, and a higher-energy $e_g$ manifold, \{d$_{x^2-y^2}$,d$_{3z^2-r^2}$\}. 
The Jahn–Teller distortion of the CuO$_6$ environment further lifts the $e_g$ degeneracy, leaving the $d_{x^2-y^2}$ orbital highest in energy and singly occupied, as illustrated in Fig. 2. 
Thus the low-energy electronic structure appears, at first sight, remarkably simple: each Cu site contributes one active $d_{x^2-y^2}$-like orbital carrying a spin-$1/2$ moment.

\begin{figure}[t]
\centering
\includegraphics[width=\columnwidth]{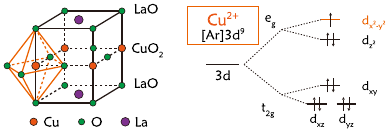}
\caption{Crystal environment and orbital structure of La$_2$CuO$_4$.
Left: layered crystal structure containing CuO$_2$ planes, with the
CuO$_6$ coordination octahedron highlighted. Center: the nominal
Cu$^{2+}$ $3d^9$ configuration. Right: crystal-field splitting of the
Cu $3d$ levels; the Jahn–Teller leaves the
$d_{x^2-y^2}$ orbital highest in energy and singly occupied.}
\label{fig:la2cuo4_crystal_field}
\end{figure}

In the conventional band picture, one electron per Cu site would produce a half-filled band and hence a metal. Experimentally, however, the undoped cuprates are insulating and exhibit strong antiferromagnetic correlations. This immediately points to the importance of strong local Coulomb repulsion.  Anderson conjectured that the essential physics of cuprates comes from the 2D CuO$_2$.
Hence, the simplest effective description is the single-band Hubbard model in 2D square lattice \cite{Hubbard1963,Anderson1987},
\begin{equation}
H_{\mathrm{Hub}}
=
-\sum_{ij,\sigma}
t_{ij}
\left(
c_{i\sigma}^{\dagger}c_{j\sigma}
+\mathrm{H.c.}
\right)
+
U\sum_i n_{i\uparrow}n_{i\downarrow},
\label{eq:hubbard}
\end{equation}
where $t_{ij}$ denotes the effective hopping between neighboring Cu-centered orbitals and $U$ is the on-site Coulomb repulsion.

In the large $U$ limit, electron double occupation at the same site becomes energetically costly and coherent charge motion is suppressed. The half-filled metallic band is then split into lower and upper Hubbard sectors separated by an interaction-induced charge gap, producing a Mott-insulating state \cite{Hubbard1963}. The charge degrees of freedom are largely frozen, while each Cu site retains a spin-$1/2$ moment.

In the strong-coupling limit, virtual hopping between neighboring sites generates an antiferromagnetic superexchange interaction. To leading order in $t/U$, the Hubbard model reduces to the Heisenberg model \cite{Chao_1977},
\begin{equation}
H_J
=
J\sum_{\langle ij\rangle}
S_i\cdot S_j,
\label{eq:heisenberg}
\end{equation}
with $J\simeq \frac{4t^2}{U}$.
The undoped CuO$_2$ plane can therefore be viewed, in this strong-coupling picture, as a square lattice of antiferromagnetically coupled spin-$1/2$ moments.

Upon hole doping, charge motion is restored, but the large-$U$ constraint remains. The resulting low-energy Hamiltonian is the $t$-$J$ model \cite{Hirsch_PhysRevLett.54.1317,BASKARAN1987,Rice_Gros},
\begin{equation}
H_{tJ}=-t\sum_{\langle ij\rangle,\sigma}
\hat{P}_G
\left(
c_{i\sigma}^{\dagger}c_{j\sigma}
+\mathrm{H.c.}
\right)
\hat{P}_G^{}
+
J\sum_{\langle ij\rangle}
\left(S_i\cdot S_j
-\frac{1}{4}n_i n_j
\right),
\label{eq:tJ}
\end{equation}
where
\begin{equation}
\hat{P}_G=
\prod_i
\left(
1-n_{i\uparrow}n_{i\downarrow}
\right)
\end{equation}
is the Gutzwiller projection operator excluding doubly occupied sites. The projection operator carries the essential memory of the Mott-insulating parent state into the doped system: carriers are allowed to move, but only within a Hilbert space from which double occupancy is prohibited. 
%The central problem is therefore fundamentally different from that of weakly interacting electrons moving in an ordinary metal.

Anderson further connected the cuprate problem to the resonating-valence-bond idea that he had introduced in 1973 \cite{Anderson1973}. In that earlier work, the RVB state described a quantum spin liquid constructed from fluctuating spin singlet bonds. Applied to the cuprates, the central idea was that the strong singlet correlations of the Mott-insulating parent state could survive upon doping and evolve into a superconducting state.

Anderson explicitly describes a RVB state  in terms of a projected BCS wavefunction \cite{Anderson1987,Anderson2004},
\begin{eqnarray}
|\Psi_{\mathrm{RVB}}\rangle&=&\hat{P}_G|\Psi_{\mathrm{BCS}}\rangle, \nonumber \\
&=&\hat{P}_G\prod_{\mathbf{k}}
\left(u_{\mathbf{k}}+v_{\mathbf{k}}c_{\mathbf{k}\uparrow}^{\dagger}
c_{-\mathbf{k}\downarrow}^{\dagger}
\right)|0\rangle.
\end{eqnarray}
The BCS part $|\Psi_{\mathrm{BCS}}\rangle$ describes coherent singlet pairing, while the Gutzwiller projection enforces the strong-correlation constraint inherited from the Mott state. 

%In this sense, the projected BCS wavefunction is naturally connected to the $t$-$J$ model: both describe mobile doped carriers moving in an antiferromagnetic background under the fundamental constraint of no double occupancy.

\section{Charge Transfer Insulator and Mott Insulator}
\label{sec:charge_transfer}
\begin{figure}[t]
\centering
\includegraphics[width=\columnwidth]{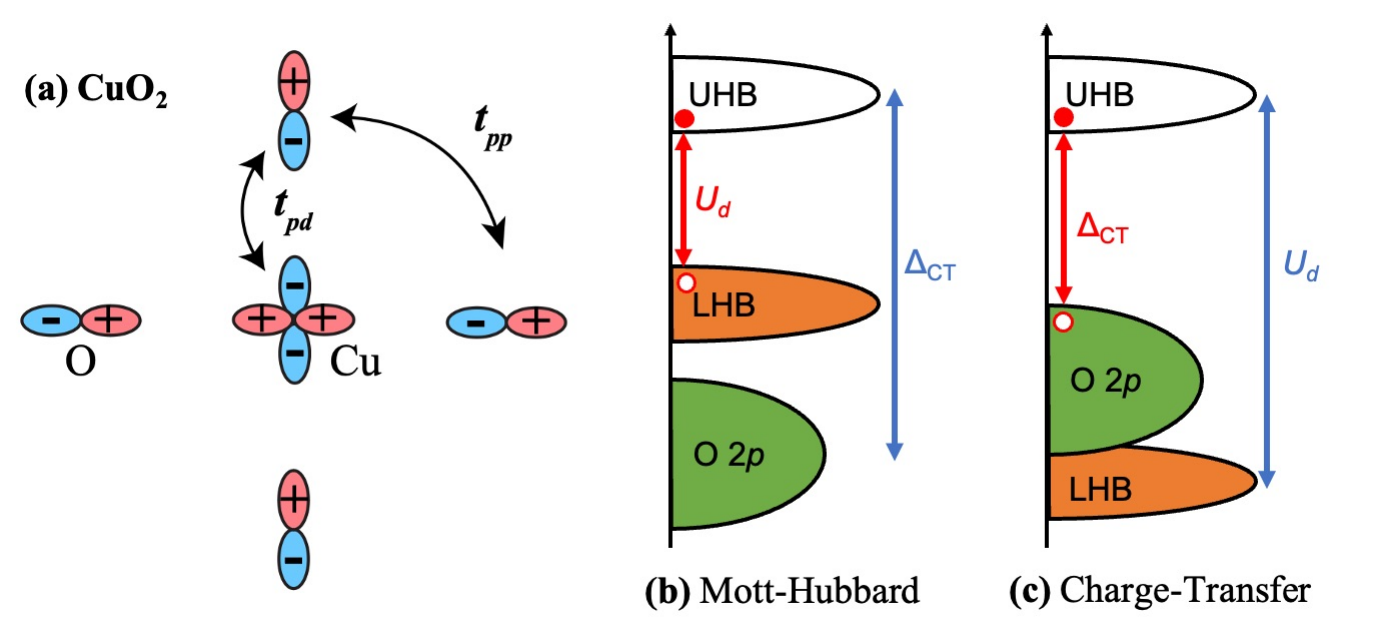}
\caption{Three-band description and the two insulating regimes.
(a) Cu $d_{x^2-y^2}$ and O $p_x,p_y$ orbitals in a CuO$_2$ unit, with
Cu--O and O--O hopping amplitudes; their signs follow from the orbital
phases. (b) In a Mott--Hubbard insulator, the ligand states lie below the
lower Hubbard band (LHB), and the lowest charge excitation connects the
LHB and upper Hubbard band (UHB) with energy scale $U_d$. Doping the hole goes to the LHB, as indicated by the red circle.
(c) In a charge-transfer insulator, the
ligand states lie between the Hubbard bands, and the lowest excitation
transfers charge from O $2p$ to the UHB with energy scale $\Delta_{\mathrm{CT}}$.  Doping the hole goes to the O $2p$.}
\label{fig:mott_charge_transfer}
\end{figure}

The one-band Hubbard model provides a remarkably economical description of the parent cuprates, retaining one active orbital per Cu site, strong on-site Coulomb repulsion, and the resulting antiferromagnetic superexchange \cite{Anderson1987,LeeNagaosaWen2006}. Microscopically, however, the CuO$_2$ plane is intrinsically a Cu--O multiorbital system \cite{Emery_PhysRevLett.58.2794,Varma1987}. The low-energy electronic states originate from strong hybridization between the Cu $3d_{x^2-y^2}$ orbital and the surrounding O $2p_\sigma$ orbitals \cite{Hybertsen1990}. In particular, once charge excitations and carrier doping are considered, the oxygen degrees of freedom become essential.

As illustrated in Fig.~\ref{fig:mott_charge_transfer}(a), the Cu ions form a square lattice, with an O ion located midway between each pair of neighboring Cu sites. The relevant Cu orbital is $d_{x^2-y^2}$, while the O $2p_x$ and $2p_y$ orbitals directed along the Cu--O bonds provide the dominant ligand states. Following the standard hole representation, we take the fully occupied Cu
$d^{10}$ and O $p^6$ configuration as the vacuum $|{\rm vac}\rangle$.
The minimal three-band, or Emery, Hamiltonian can then be written as
\begin{eqnarray}
	H_E &=&
	\epsilon_d \sum_{i,\sigma}
	d_{i\sigma}^\dagger d_{i\sigma}
	+
	\epsilon_p \sum_{l,\sigma}
	p_{l\sigma}^\dagger p_{l\sigma}
	+
	U_d\sum_i
	\hat n_{i\uparrow}^d
	\hat n_{i\downarrow}^d
	\nonumber\\
	&&+
	t_{pd}\sum_{\langle il\rangle,\sigma}
	\left(
	d_{i\sigma}^\dagger p_{l\sigma}
	+{\rm H.c.}
	\right)
	+
	t_{pp}\sum_{\langle ll'\rangle,\sigma}
	\left(
	p_{l\sigma}^\dagger p_{l'\sigma}
	+{\rm H.c.}
	\right).
	\label{eq:emery}
\end{eqnarray}
Here $d_{i\sigma}^\dagger$ creates a hole with spin $\sigma$ in the Cu
$3d_{x^2-y^2}$ orbital at site $i$, while $p_{l\sigma}^\dagger$ creates a
hole in the O $2p_x$ or $2p_y$ orbital at site $l$. The parameters $t_{pd}$
and $t_{pp}$ denote Cu--O and O--O hopping amplitudes, respectively, and
$U_d$ is the on-site Coulomb repulsion on Cu.
A central energy scale of the three-band problem is the charge-transfer
energy,
\begin{equation}
	\Delta_{\mathrm{CT}}
	=
	\epsilon_p-\epsilon_d,
	\label{eq:charge_transfer_energy}
\end{equation}
which measures the energy cost of placing a
hole on an oxygen ligand relative to a Cu site.

We can now ask a more microscopic question: what is the nature of the
lowest-energy charge excitation of the insulating parent compound? This
question forms the basis of the Zaanen--Sawatzky--Allen classification of
correlated insulators \cite{Zaanen1985}, and can be understood directly from
the schematic density of states shown in Fig.~\ref{fig:mott_charge_transfer}(b,c).

For a conventional single-band Mott insulator at half filling, the strong
on-site Coulomb interaction splits the partially filled $d$ band into an
occupied lower Hubbard band (LHB) and an unoccupied upper Hubbard band
(UHB), as illustrated in Fig.~\ref{fig:mott_charge_transfer}(b). When
\begin{equation}
	U_d<\Delta_{\mathrm{CT}},
\end{equation}
the O $2p$ states lie below the Cu LHB, so that the highest occupied states
are predominantly of Cu $3d$ character. Hole doping therefore removes
electrons primarily from the Cu LHB. Correspondingly, the lowest charge
excitation remains within the Cu $3d$ sector,
\begin{equation}
	d^9+d^9
	\longrightarrow
	d^8+d^{10},
	\label{eq:dd_excitation}
\end{equation}
with an energy scale controlled mainly by $U_d$. This regime is referred to
as a Mott--Hubbard insulator.

The situation is different in La$_2$CuO$_4$. Here,
\begin{equation}
	\Delta_{\mathrm{CT}}<U_d,
\end{equation}
so that the O $2p$ states lie energetically between the Cu lower and upper
Hubbard bands, as shown in Fig.~\ref{fig:mott_charge_transfer}(c). The
highest occupied states therefore have strong oxygen character, and an
additional doped hole is introduced predominantly into the ligand $2p$
sector \cite{Chen1991,Uchida1991}. Correspondingly, the lowest charge excitation transfers an electron
from oxygen to copper,
\begin{equation}
	d^9p^6
	\longrightarrow
	d^{10}p^5
	\equiv
	d^{10}\underline{L},
	\label{eq:ct_excitation}
\end{equation}
where $\underline{L}$ denotes a ligand hole. The insulating gap is therefore
set primarily by the charge-transfer energy $\Delta_{\mathrm{CT}}$, rather
than by $U_d$ alone. This defines the charge-transfer-insulator regime of the
Zaanen--Sawatzky--Allen classification.

%The parent cuprates belong to this regime: the large Cu Coulomb repulsion
%produces localized spin-$1/2$ moments, while the lowest charge excitations
%necessarily involve both Cu $3d$ and O $2p$ states
%\cite{Zaanen1985,Hybertsen1990,Uchida1991}. An immediate consequence is that a hole doped
%into the CuO$_2$ plane has substantial oxygen-ligand character \cite{Chen1991}.

\section{Zhang--Rice singlet and the microscopic origin of the one-band description}
\label{sec:zrs}

The charge-transfer nature of the cuprates implies that a doped hole has
substantial oxygen character rather than forming a bare Cu $d^8$ state.
Zhang and Rice showed that this apparent conflict with the one-band
description is resolved by the formation of a local Cu--O singlet
\cite{ZhangRice1988}.

\begin{figure}[t]
\centering
\includegraphics[width=\columnwidth]{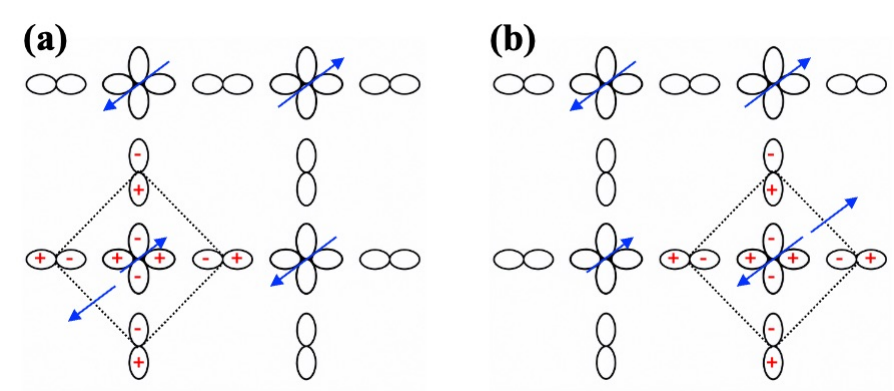}
\caption{Motion of a Zhang--Rice singlet in the CuO$_2$ plane.
Panels (a) and (b) show the singlet centered on two neighboring Cu sites
before and after a hopping process. The singlet exchanges position with
the neighboring Cu spin, corresponding to the motion of a spinless vacancy
in the effective one-band description. The dotted diamond indicates the
oxygen ligand-hole combination, and the red signs denote orbital phases.
The blue arrows illustrate an antiparallel Cu--ligand spin configuration;
the singlet is the quantum superposition in Eq.~\ref{eq:zrs}.}
\label{fig:zrs_ligand_hole}
\end{figure}

Consider the four O $2p_\sigma$ orbitals surrounding a Cu site. Their
phase-coherent combination with the same symmetry as the Cu
$d_{x^2-y^2}$ orbital can be written schematically as
\begin{equation}
	P_{i\sigma}^{\dagger}
	=
	\frac{1}{2}
	\sum_{l\in i}
	s_{il}\,
	p_{l\sigma}^{\dagger},
	\label{eq:ligand_state}
\end{equation}
where $s_{il}=\pm1$ reflects the relative phases of the Cu
$d_{x^2-y^2}$ and O $2p_\sigma$ orbitals, as illustrated in Fig.~\ref{fig:zrs_ligand_hole}. The doped ligand hole carries
spin $1/2$ and couples antiferromagnetically to the spin-$1/2$ Cu $d^9$
hole. The lowest local state is therefore the spin singlet
\begin{equation}
	|{\rm ZRS}\rangle_i
	=
	\frac{1}{\sqrt{2}}
	\left(
	d_{i\uparrow}^{\dagger}P_{i\downarrow}^{\dagger}
	-
	d_{i\downarrow}^{\dagger}P_{i\uparrow}^{\dagger}
	\right)
	|{\rm vac}\rangle ,
	\label{eq:zrs}
\end{equation}
with total spin $S_{\rm tot}=0$. This composite Cu--O state is the
Zhang--Rice singlet, illustrated in Fig.~\ref{fig:zrs_ligand_hole}. 

The crucial consequence is that the Zhang--Rice singlet has exactly the
quantum numbers required to represent a doped hole in the one-band
description. For an undoped CuO$_4$ unit, the two low-energy states of a single hole are
\begin{equation}
	|d^9,\uparrow\rangle,
	\qquad
	|d^9,\downarrow\rangle ,
\end{equation}
whereas a hole-doped unit (2 holes) is represented by the spinless Zhang--Rice
singlet. Thus the local Hilbert space maps as
\begin{equation}
	\boxed{
		\begin{aligned}
			|d^9,\uparrow\rangle &\longleftrightarrow |\uparrow\rangle,\\
			|d^9,\downarrow\rangle &\longleftrightarrow |\downarrow\rangle,\\
			|{\rm ZRS}\rangle &\longleftrightarrow |0\rangle .
	\end{aligned}}
	\label{eq:zrs_mapping}
\end{equation}
In particular, the empty site $|0\rangle$ of the effective one-band model
does not correspond microscopically to a bare Cu $d^8$ state; it represents
a CuO$_4$ unit in which the oxygen ligand hole and Cu $d^9$ spin have formed
a Zhang--Rice singlet. 

The connection to the $t$--$J$ model becomes especially transparent by
considering the motion of the singlet, in Fig.~\ref{fig:zrs_ligand_hole}. Microscopically, a Zhang--Rice
singlet motion becomes  the projected hopping process of the $t$--$J$ model. Equivalently,
the effective kinetic term takes the form
\begin{equation}
	H_t
	=
	-\sum_{\langle ij\rangle,\sigma}
	t_{ij}^{\rm eff}\,
	\tilde c_{i\sigma}^{\dagger}
	\tilde c_{j\sigma}
	+\mathrm{H.c.},
	\qquad
	\tilde c_{i\sigma}
	=
	c_{i\sigma}(1-n_{i\bar\sigma}),
	\label{eq:zrs_tj_hopping}
\end{equation}
where the projection excludes double occupation. Together with the antiferromagnetic superexchange between the remaining
Cu $d^9$ spins, this projected hopping reproduces the $t$--$J$ model
introduced above. 
It should be noted that, when describing the propagation of Zhang--Rice singlets, the Cu-centered oxygen ligand states on different plaquettes are not mutually orthogonal because neighboring CuO$_4$ units share oxygen sites. One therefore first constructs an orthogonal set of ligand Wannier states before deriving the effective hopping between Zhang--Rice singlets.
The Zhang--Rice construction therefore provides the
microscopic bridge between the multiorbital charge-transfer problem and the
one-band description: although the physical doped hole has strong oxygen
character, at low energies it behaves as a single spinless vacancy moving
through the Cu spin background.

\section{Microscopic tests of the Zhang--Rice description}

The Zhang--Rice construction can be tested directly by solving small
Cu--O clusters in the sector containing one additional hole. The first
question is whether the lowest two-hole state is indeed the singlet assumed
in the effective description. Cluster and impurity calculations found that,
for parameters appropriate to the charge-transfer cuprates, the oxygen
ligand hole forms a strongly bound singlet with the Cu $d^9$ spin
\cite{EskesSawatzky1988,EskesSawatzky1991,OhtaTohyamaMaekawa1991}. The relevant ligand orbital has the same
$b_{1g}$ symmetry as the Cu $d_{x^2-y^2}$ orbital, and their spin-singlet
combination forms an overall fully symmetric state. Importantly, this state
is not a pure ionic configuration: its wave function contains substantial
hybridization among $d^9\underline{L}$, $d^8$, and other Cu--O charge
configurations. The Zhang--Rice singlet should therefore be viewed as a
covalent many-body state.

A more stringent test is whether these local singlets generate the correct
low-energy spectrum when several Cu sites are included. Exact
diagonalization studies of finite three-band clusters showed that their
low-energy states can be reproduced by an effective one-band model with
projected hopping and antiferromagnetic exchange
\cite{Hybertsen1990,RiceMilaZhang1991,BatistaAligia1993,BatistaAligia1994Erratum}. In particular, the agreement in
the number, symmetry, and splittings of the low-energy states provides
strong evidence that the higher-energy Cu--O configurations can be
integrated out and that the Zhang--Rice singlet can be identified with the
empty site of the effective one-band Hilbert space \cite{TohyamaMaekawa1990,Jefferson1992,Feiner1996}.

The resulting carrier dynamics provide an additional benchmark.
Calculations of the single-hole dispersion showed that an extended
$t$--$J$ description, including longer-range hopping processes inherited
from the underlying Cu--O network, can reproduce the main features obtained
from three-band models and observed experimentally
\cite{Nazarenko1995,BelinicherChernyshev1994}. These studies support the Zhang--Rice reduction over
the low-energy window relevant to lightly doped cuprates, while also making
clear that its quantitative accuracy depends on microscopic parameters and
on the separation from competing Cu--O states \cite{Raimondi1996,Macridin2005,JiangScalapinoWhite2023}.

\section{Experimental evidence for the Zhang--Rice picture}
\label{sec:experimental_zrs}

The Zhang--Rice construction makes two closely related statements about
the low-energy electronic structure of hole-doped cuprates. First, because
the parent compounds are charge-transfer insulators, a doped hole has
substantial oxygen $2p$ character. The oxygen hole, however, does not
remain an independent low-energy degree of freedom, but becomes strongly
coupled to the neighboring Cu spin. Second, after this local Cu--O
reorganization, the resulting low-energy carrier can be represented
approximately by a single effective degree of freedom moving on the Cu
lattice. These two aspects can be tested experimentally by combining
oxygen-sensitive spectroscopy, spin probes, and momentum-resolved
photoemission.

\begin{figure}[t]
\centering
\includegraphics[width=0.80\columnwidth]{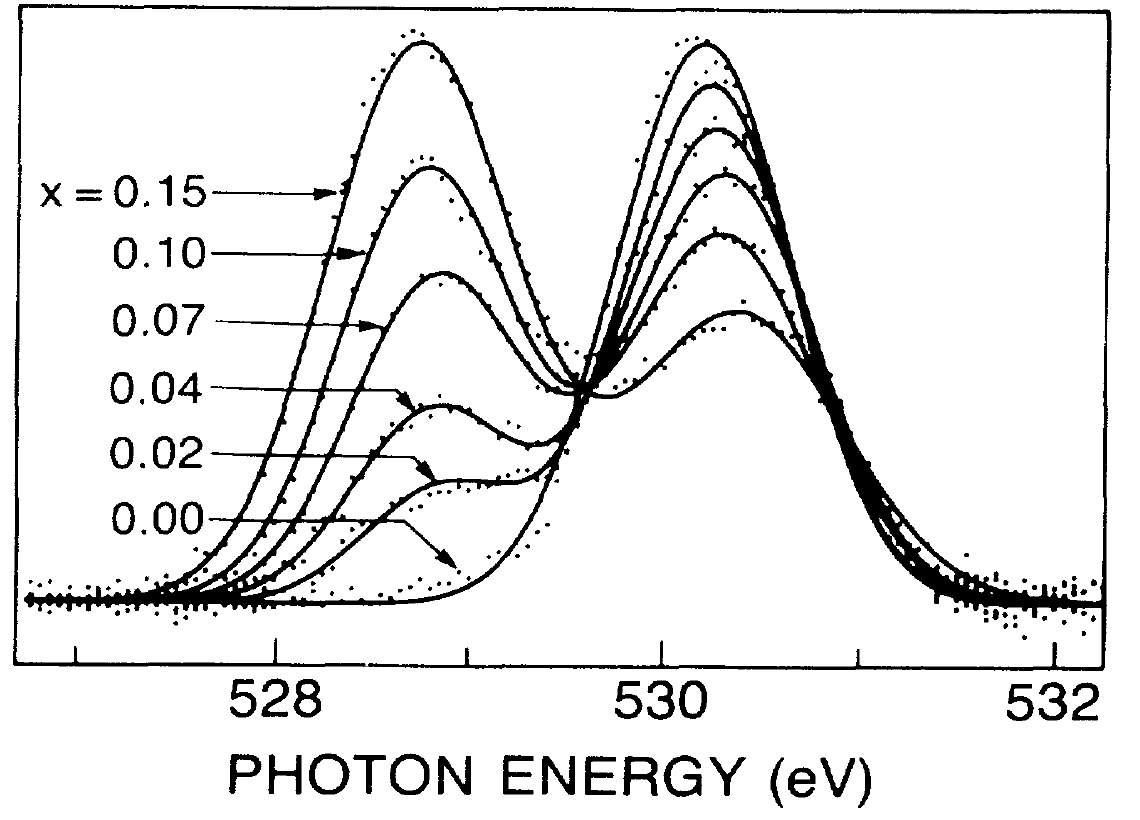}
\caption{Oxygen $K$-edge XAS evidence for the oxygen character of doped
holes. Background-subtracted oxygen pre-edge absorption spectra of LSCO
at the indicated Sr concentrations. The ordinate represents normalized
fluorescence yield, and the solid curves are fits with two Gaussian
components. The lower-energy feature gains weight with hole doping,
consistent with oxygen-derived Zhang--Rice-related states \cite{Chen1991}.}
\label{fig:xas_evidence}
\end{figure}

\begin{figure}[t]
\centering
\includegraphics[width=\columnwidth]{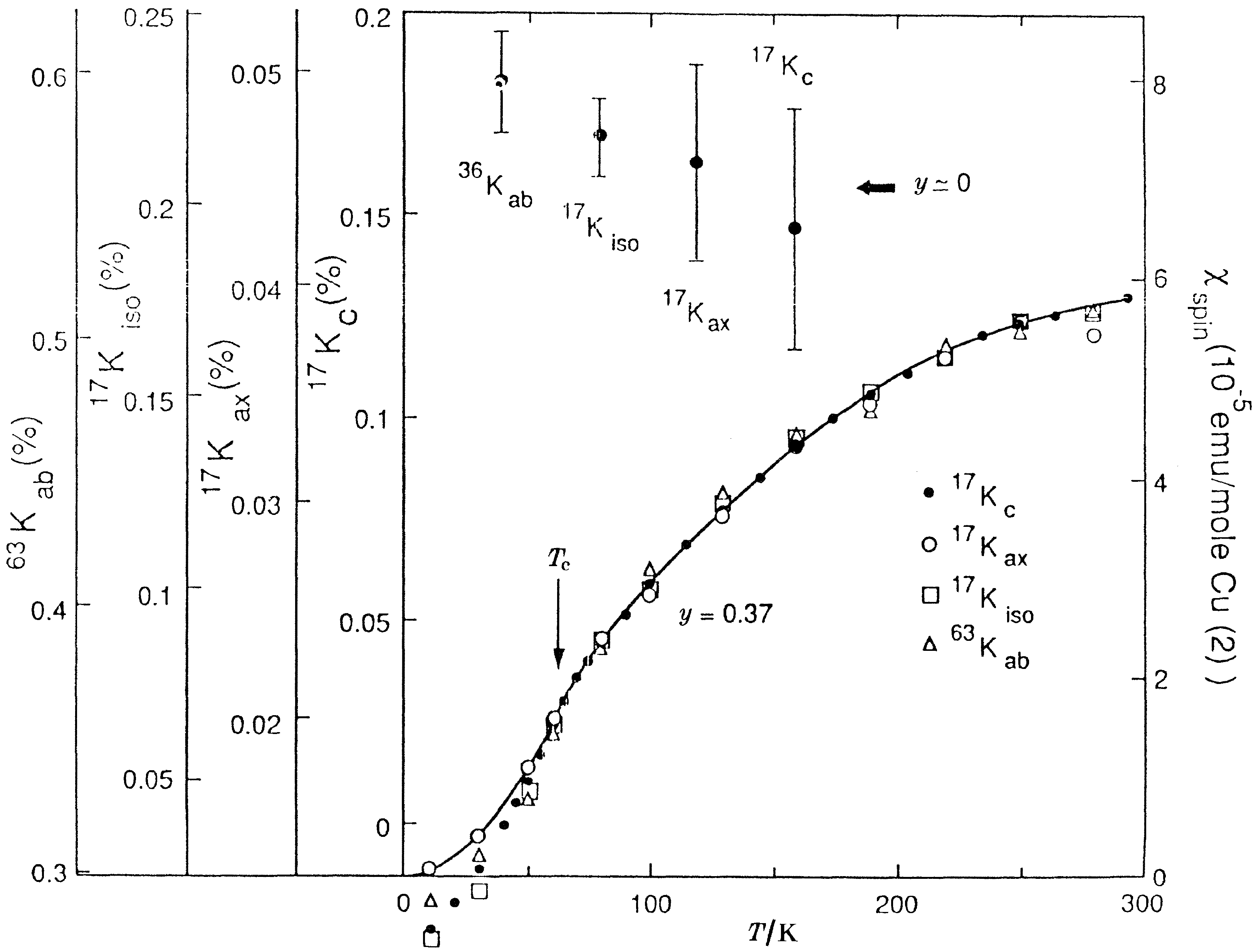}
\caption{NMR evidence for a coupled Cu--O spin response. Cu and O Knight
shifts in underdoped YBCO, displayed with different vertical scales and
offsets to expose their common temperature dependence \cite{Takigawa1991}.}
\label{fig:nmr_evidence}
\end{figure}

\subsection{Hole doping to oxygen}
The Zhang--Rice picture describes charge carriers in doped charge transfer insulator. It require the doped hole to have
substantial oxygen-ligand character. Direct evidence comes from O $K$-edge
x-ray absorption spectroscopy (XAS). As shown in
Fig.~\ref{fig:xas_evidence}, Chen \textit{et al.} observed a
pronounced doping-induced redistribution of spectral weight in
La$_{2-x}$Sr$_x$CuO$_4$ (LSCO) \cite{Chen1991}. In the parent compound
($x=0$), the spectrum is dominated by an absorption feature near
530.3~eV. Upon hole doping up to $x=0.15$, an additional low-energy feature
emerges around 528.8~eV and rapidly gains spectral weight.

This O $K$-edge XAS is detecting the transition from core level ${\rm O}\;1s$ state to on unoccupied state.
This additional peak shows that as an additional hole is introduced, the  ${\rm O}\;2p$ becomes unoccupied, with the transition
\begin{equation}
	{\rm O}\;1s \longrightarrow {\rm O}\;2p .
\end{equation}
The emergence of the 528.8~eV feature therefore demonstrates that hole
doping creates substantial unoccupied O $2p$ spectral weight. In other
words, the doped holes cannot be described simply as bare Cu $d^8$
configurations, but reside to a substantial extent in the oxygen-ligand
sector, as expected for a doped charge-transfer insulator. Additional experimental evidence supports this picture. Earlier O $1s$ electron-energy-loss measurements had already shown that the doping-induced states near the Fermi level carry predominantly O $2p$ character \cite{Nucker1988}. Polarization-dependent O $1s$ and Cu $2p$ XAS further demonstrated that these states are mainly associated with in-plane orbitals, consistent with the Cu--O bonding network of the CuO$_2$ plane \cite{Pellegrin1993}.

The Zhang--Rice picture further requires that this ligand hole does not
behave as an independent low-energy spin degree of freedom, but is strongly
coupled to the Cu spin. Nuclear Magnetic Resonance (NMR) measurements provide evidence for such a
coupled Cu--O spin response. The transferred-hyperfine framework developed
by Mila and Rice connects the shifts at the Cu and ligand nuclei to the
correlated Cu-spin response \cite{MilaRice1989}. Site-resolved $^{17}$O
NMR also showed that the planar oxygen spin density resides predominantly
in the bonding $2p_\sigma$ orbitals \cite{Takigawa1989}. Takigawa
\textit{et al.} subsequently found that the
$^{17}$O and $^{63}$Cu Knight shifts in underdoped YBCO exhibit essentially
the same temperature dependence in the normal state
\cite{Takigawa1991}, as shown in Fig.~\ref{fig:nmr_evidence}.
More quantitatively, we denote by $^{63}K_{ab}$ the Knight shift of the
planar Cu site for a magnetic field applied within the $ab$ plane
($H\perp c$). For the planar O sites, $^{17}K_{\parallel}$ and
$^{17}K_{\perp}$ denote the Knight shifts for an in-plane magnetic field
parallel and perpendicular to the Cu--O bond, respectively, while
$^{17}K_c$ denotes the shift for $H\parallel c$. The axial and isotropic
components of the $^{17}$O Knight-shift tensor are then defined as
\begin{equation}
	^{17}K_{\rm ax}
	=
	\frac{^{17}K_{\parallel}-^{17}K_{\perp}}{3},
	\qquad
	^{17}K_{\rm iso}
	=
	\frac{^{17}K_{\parallel}+^{17}K_{\perp}+^{17}K_c}{3}.
\end{equation}
Here, $K_{\rm ax}$ reflects the anisotropic contribution associated
primarily with the O $2p$ spin density, whereas $K_{\rm iso}$ contains
the isotropic contact contribution. For $T>60$~K, these oxygen Knight
shifts and the Cu Knight shift obey the linear relations
\begin{align}
	^{17}K_{\rm ax}(T)
	&= 0.1886\,^{17}K_c(T)+0.151\% , \\
	^{17}K_{\rm iso}(T)
	&= 1.057\,^{17}K_c(T)+0.039\% , \\
	^{63}K_{ab}(T)
	&= 1.522\,^{17}K_c(T)+0.32\% .
\end{align}

Since the spin contribution to the Knight shift probes the local spin
susceptibility through the corresponding hyperfine coupling, these linear
relations indicate that the Cu and O nuclei predominantly probe a common
temperature-dependent spin susceptibility. A broader comparison of
$^{63}$Cu, $^{17}$O, and $^{89}$Y NMR and NQR measurements likewise showed
that their relaxation data can be described in terms of a single dynamical
spin susceptibility \cite{WalstedtWarren1990}. Thus, although hole doping
introduces substantial oxygen charge character, it does not generate a
separate oxygen-spin susceptibility with an independent temperature
dependence.

Taken together, the XAS and NMR results reveal two complementary aspects
of the doped charge-transfer system: the doped hole has substantial
O $2p$ character, while the low-energy Cu and O spin responses remain
strongly coupled. This combination is precisely the physical setting of
the Zhang--Rice construction, in which the oxygen ligand hole is
incorporated into a correlated Cu--O state rather than surviving as an
independent low-energy degree of freedom.

\subsection{From Cu--O states to an effective one-band carrier}
The second question is whether the intrinsically multiorbital Cu--O system
can nevertheless be reduced to a single dominant electronic degree of
freedom at low energies. Angle-resolved photoemission spectroscopy (ARPES)
provides a direct probe of this issue by resolving the momentum dependence
and dispersion of the low-energy electronic states
\cite{Damascelli2003}. Comparisons of photoemission spectra across
cuprate families support a common description in terms of correlated
carriers with hopping beyond nearest neighbors \cite{Damascelli2003,Wells1995,LaRosa1997,Kim1998,Ino1999,Ino2002,Ding1997,Valla1999}.
Here, we take hole-doped La$_{2-x}$Sr$_x$CuO$_4$ as a representative
example \cite{Yoshida2006}.

\begin{figure}[t]
	\centering
	\includegraphics[width=\columnwidth]{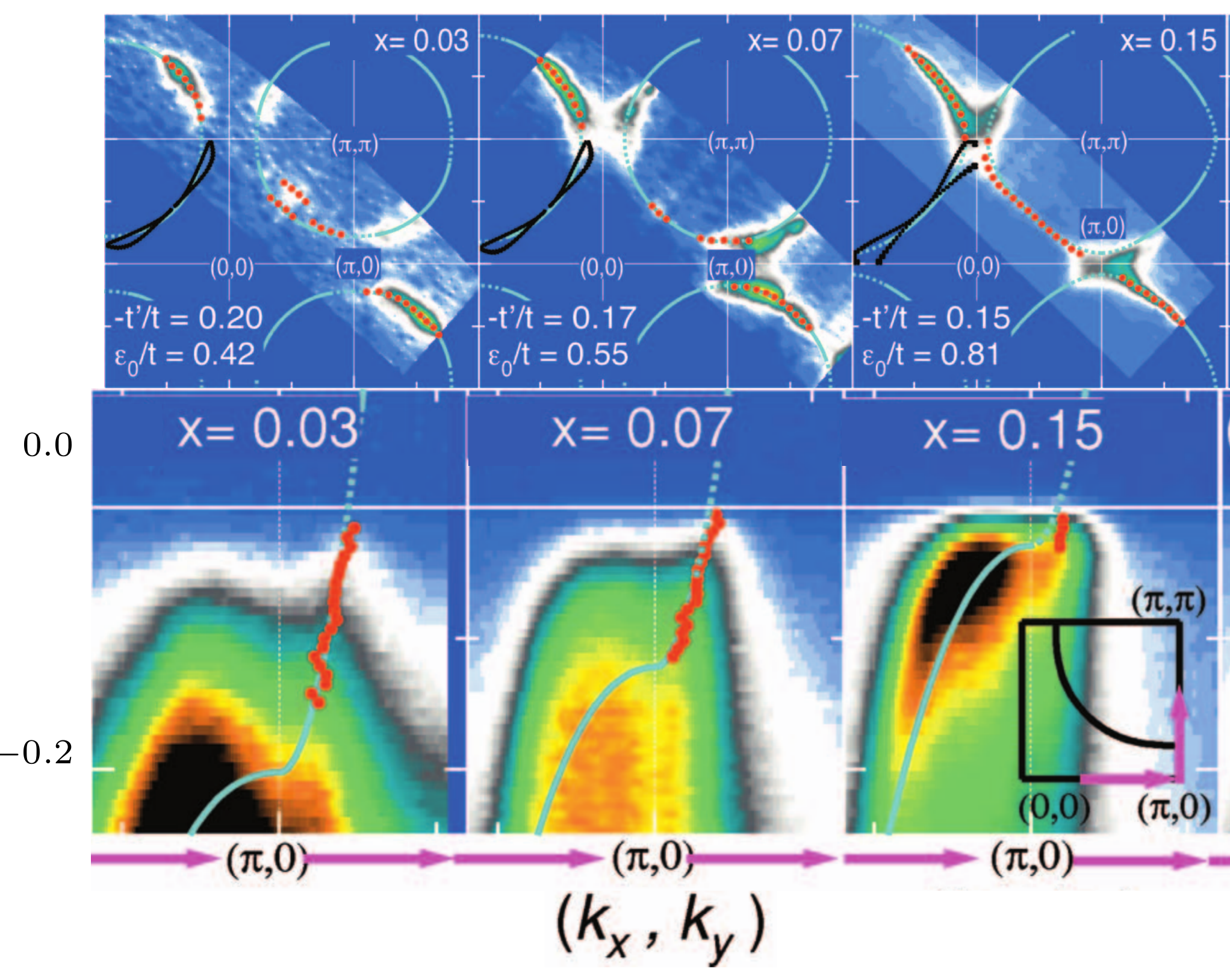}
	\caption{Doping evolution of the low-energy electronic structure of
		La$_{2-x}$Sr$_x$CuO$_4$ measured by ARPES. Upper: spectral weight at
		the Fermi energy for $x=0.03$, $0.07$, and $0.15$. Red points mark
		Fermi momenta obtained from momentum-distribution-curve peaks, blue
		curves are two-dimensional single-band tight-binding interpolations.
		Lower: energy--momentum intensity along the symmetry path
		$(0,0)$--$(\pi,0)$--$(\pi,\pi)$ for the same doping series. Red points
		mark momentum-distribution-curve peaks and blue curves show the
		tight-binding interpolation. The vertical scale in the lower row is
		$E-E_F$ in eV, with labeled ticks at 0.0 and $-0.2$~eV \cite{Yoshida2006}.}
	\label{fig:arpes_evolution}
\end{figure}

In lightly doped La$_{2-x}$Sr$_x$CuO$_4$, low-energy spectral weight
appears first predominantly near the nodal direction. A systematic ARPES study over the wide doping range
$x=0.03$--$0.30$ follows the evolution of these states from the underdoped
to the overdoped regime \cite{Yoshida2006}. As shown in the upper panel of
Fig.~\ref{fig:arpes_evolution}, the low-energy spectral weight at small
$x$ is concentrated around the nodal region, while the antinodal spectral
weight is strongly suppressed by the pseudogap
\cite{Damascelli2003}. Despite this pronounced
momentum-dependent redistribution of spectral weight, the Fermi momenta
extracted from momentum-distribution curves define an underlying Fermi
surface that evolves continuously with doping. Remarkably, this evolution
can be parameterized by a two-dimensional single-band tight-binding
dispersion over the entire doping range.

The energy--momentum maps in the lower panel of
Fig.~\ref{fig:arpes_evolution} provide a complementary view of the same
evolution. At low doping, the antinodal spectra are broad and strongly
depleted near the Fermi level, whereas near optimal doping a sharper
quasiparticle branch crosses the Fermi level.
Nevertheless, throughout
the doping series the peak positions can be traced as a single principal
dispersing feature and are described by the same effective tight-binding
band used to parameterize the underlying Fermi surface
\cite{Yoshida2006}. These observations support the propagation aspect of the Zhang--Rice
picture. Although the microscopic doped hole has substantial Cu--O
multiorbital character, the resulting low-energy states organize
predominantly into an effective single-band structure.

Beyond the XAS, NMR, and ARPES measurements discussed above, other
spectroscopic techniques have provided complementary evidence for the
Zhang--Rice singlet picture. For example, spin-resolved resonant photoemission has
revealed the predominantly singlet character of the lowest electron-removal
states in Bi2212 and LSCO \cite{Brookes2001,Brookes2015}, while resonant
inelastic X-ray scattering (RIXS) has identified excitations associated with
Zhang--Rice singlets through their characteristic polarization dependence
\cite{Harada2002}. Together, these observations provide further experimental
support for the Zhang--Rice singlet picture in cuprates.

\section{STM in lightly doped cuprates}
\label{sec:stm}

The Zhang--Rice construction describes the local many-body state created
when a hole is introduced into the CuO$_2$ plane. In most spectroscopic
measurements, however, the response is averaged over many doped carriers,
making it difficult to isolate the electronic structure associated with a
single hole. The extremely lightly doped regime provides a particularly
clean setting for this purpose, because individual dopants are sufficiently
separated that the electronic state associated with a single doped hole can
be resolved directly in real space by scanning tunnelling microscopy (STM).
STM and scanning tunnelling spectroscopy have been widely used to probe the
superconducting gap and pseudogap, impurity-induced states, quasiparticle
interference, and nanoscale electronic order in cuprate superconductors
\cite{Pan1998,Renner1998,Yazdani1999,Pan2000,Hoffman2002,Hanaguri2004,Fischer2007}.

\begin{figure}[t]
	\centering
	\setlength{\unitlength}{\columnwidth}
	\begin{picture}(1,0.489)
		\put(0,0){\includegraphics[width=\columnwidth]{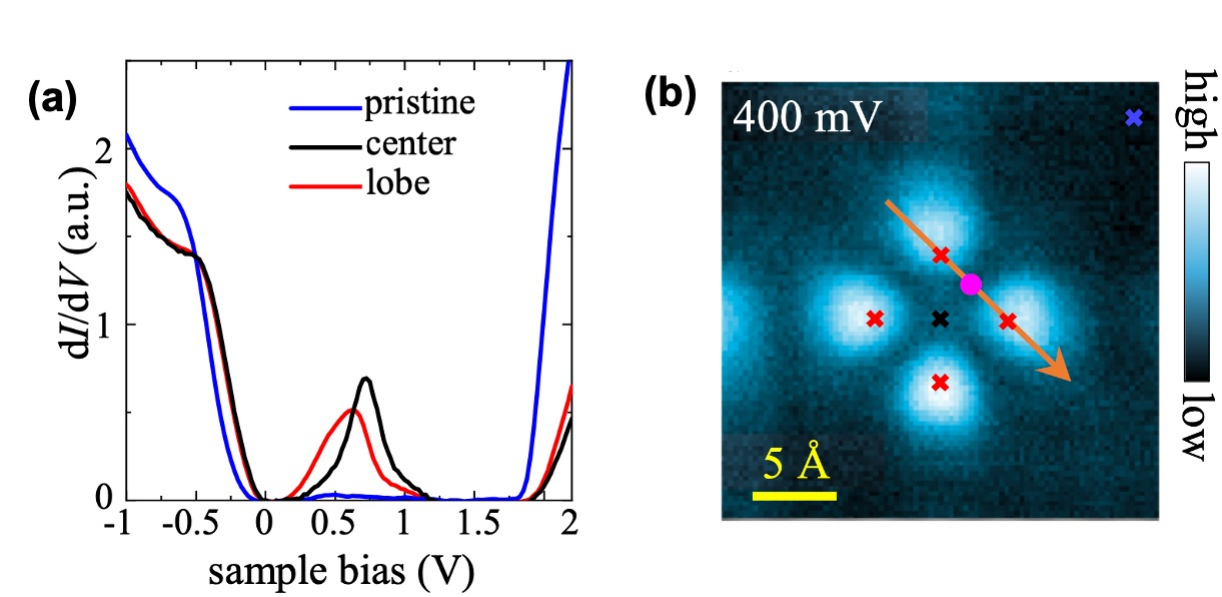}}
		\put(0.015,0.400){\colorbox{white}{\strut\textbf{(a)}}}
		\put(0.500,0.400){\colorbox{white}{\strut\textbf{(b)}}}
	\end{picture}
	\caption{STM signatures of a localized Zhang--Rice singlet in lightly
		hole-doped Ca$_2$CuO$_2$Cl$_2$.
		(a) Differential conductance measured in a pristine region (blue)
		and at the center (black) and lobe (red) of an isolated dopant-bound
		state. (b) Conductance map at 400~mV, showing four bright lobes
		around a suppressed center. The magenta dot marks the Na dopant
		position, and the scale bar is 5~\AA\ \cite{Ye2026}.}
	\label{fig:stm_localized_zrs}
\end{figure}

A recent STM study of lightly hole-doped Ca$_2$CuO$_2$Cl$_2$ provides such
a realization \cite{Ye2026}. Replacing a Ca$^{2+}$ ion by Na$^{+}$
introduces one hole into the neighboring CuO$_2$ plane, where the dopant
potential can localize the carrier. Figure~\ref{fig:stm_localized_zrs}(a)
compares tunnelling spectra measured in a pristine region and at the center
and lobes of an isolated clover-shaped state. The pristine spectrum exhibits
a charge-transfer gap of approximately 2~eV, whereas near the dopant a broad
in-gap resonance appears at positive bias around 0.6--0.7~V. Its emergence
is accompanied by a redistribution of spectral weight from the upper
Hubbard band and a shift of the occupied charge-transfer band toward the
Fermi level \cite{Ye2026}. At 400~mV, the conductance map in
Fig.~\ref{fig:stm_localized_zrs}(b) displays four bright lobes surrounding
a suppressed center. Importantly, the clover is centered on a nearby Cu
site rather than directly on the Na dopant, consistent with a Cu-centered
state localized by the surrounding electrostatic potential. The in-gap
resonance together with its confined real-space pattern therefore provides
a direct spectroscopic signature of a localized electronic state associated
with the doped hole.

Li \textit{et al.} investigated the microscopic origin of this state
using the three-band Hubbard model with a local dopant potential
\cite{Li2026}. The bound oxygen ligand hole couples to the central Cu spin,
forming a localized Zhang--Rice singlet. The calculated electron-addition
spectrum exhibits an in-gap resonance consistent with the STM spectra.
Accounting for tunnelling through the surface Cl orbitals introduces
interference between tunnelling paths, reproducing the four bright lobes
and suppressed center observed experimentally. Agreement between the
calculated spectrum and spatial pattern supports the interpretation of
the dopant-bound state as a localized Zhang--Rice singlet.

\section{Beyond cuprates}
\label{sec:beyond_cuprates}

The Zhang--Rice construction extends beyond the Cu $d^9$
configuration: hybridization and local interactions in a charge-transfer
system can bind a ligand hole to a transition-metal moment, forming a
low-energy composite state \cite{Bala1994,Taguchi2008}. Its total spin
depends on both the ionic spin state and the exchange coupling to the
ligand hole. In the cuprates,
a Cu$^{2+}$ ion carries $S_d=1/2$, and its antiferromagnetic coupling to a
ligand-hole spin $s_L=1/2$ produces the familiar Zhang--Rice singlet.
For Ni$^{2+}$ in the octahedral environment of NiO, Hund's coupling
stabilizes a high-spin $d^8$ configuration with $S_d=1$. Coupling an
oxygen ligand hole to this moment gives
the low-spin $S_{\rm tot}=1/2$
state. The corresponding composite is a \emph{Zhang--Rice doublet}.

NiO provides a well-studied example. Historically treated as a prototype
Mott insulator, it is classified more precisely as a charge-transfer
insulator \cite{Zaanen1985}. Strong-coupling calculations identified a
low-energy sector of Zhang--Rice bound states in its electron-removal
spectrum \cite{Bala1994}. Taguchi \textit{et al.}\ subsequently combined
hard- and soft-x-ray photoemission with configuration-interaction
calculations to associate the lowest-binding-energy valence features
with Zhang--Rice doublets \cite{Taguchi2008}. Their analysis resolves
doublet states of $x^2-y^2$ and $3z^2-r^2$ orbital character. The first
ionization states thus have substantial $d^8\underline{L}$ character,
mixed with other configurations by Ni--O hybridization, while predominantly
$d^7$ states occur at higher binding energy.
A similar physics of Zhang--Rice doublets is also applied to La$_3$Ni$_2$O$_7$ \cite{Jiang_2024}.

\section{Outlook}
\label{sec:outlook}

The Zhang--Rice singlet provides a microscopic bridge between the
multiorbital charge-transfer physics of the CuO$_2$ plane and the
effective one-band description of the cuprates. Its central idea is that a
doped oxygen hole does not remain an independent ligand excitation, but
reorganizes together with the Cu spin into a low-energy composite state.
Recent real-space STM studies have given this local picture a new
experimental dimension by resolving dopant-bound states that are closely
connected to localized Zhang--Rice physics.

%Important questions remain at finite doping, where neighboring singlets
%overlap and oxygen degrees of freedom may no longer be reducible to a
%simple one-band description. 
More broadly, the appearance of Zhang--Rice
doublets in NiO and nickelate superconductors shows that the Zhang--Rice
idea extends beyond cuprates. Ligand holes can combine with correlated
transition-metal moments to form a wider class of low-energy composite
states, whose spin and orbital character depend on the underlying atomic
configuration. Understanding how these local composite states evolve into
itinerant carriers and collective phases remains an important direction
for correlated charge-transfer materials. The Zhang-Rice singlet bridges cuprates to the single band $t$-$J$ like model as Anderson proposed.
While it is generally conjectured that the model contains many aspects of physics in cuprates, it remains to be resolved whether it leads to high T$_c$ superconductivity.

\section*{Acknowledgments}
We acknowledge the support by the National Natural Science Foundation of China (Grant NSFC-12494594, and NSFC-12574150), the Chinese Academy of Sciences Project for Young Scientists in Basic Research (2022YSBR-048), the Innovation program for Quantum Science and Technology (Grant No. 2021ZD0302500), and Chinese Academy of Sciences under contract No. JZHKYPT-2021-08.

\section*{Conflict of interest}
The authors declare that they have no conflict of interest.

\bibliographystyle{apsrev4-2}
\bibliography{references}

\end{document}